\documentclass[%
 reprint, 
 amsmath,amssymb,
 aps, physrev,
 superscriptaddress,
prb,
]{revtex4-2}

\usepackage{graphicx}
\usepackage{dcolumn}
\usepackage{bm}
\usepackage{physics}
\usepackage{xcolor}
\usepackage{lmodern}
\usepackage{ulem}
\usepackage{hyperref}

\newcommand{\Rp}{\mathbf{R_p}}
\newcommand{\Rel}{\mathbf{R_e}}
\newcommand{\bfk}{\mathbf{k}}
\newcommand{\bfq}{\mathbf{q}}

\usepackage{ulem} 

\begin{document}


\title{Unconventional Thermoelectricity from Dynamical Electron-Phonon Coupling}%

\author{David J. Abramovitch}
\affiliation{Center for Computational Quantum Physics, Flatiron Institute, 162 5th Avenue, New York, New York 10010, USA}
\author{Jennifer Coulter}
\affiliation{Center for Computational Quantum Physics, Flatiron Institute, 162 5th Avenue, New York, New York 10010, USA}
\author{Andrew J. Millis}
\affiliation{Center for Computational Quantum Physics, Flatiron Institute, 162 5th Avenue, New York, New York 10010, USA}
\affiliation{Department of Physics, Columbia University, New York, New York 10027, USA}

\date{\today}

\begin{abstract}
Electronic correlation both renormalizes the strength of the coupling between electrons and phonons and introduces less explored many-body effects such as a dependence of the coupling on electronic frequency. In this letter, we develop a supercell finite-difference method to calculate the correlation-renormalized electron-phonon coupling at all phonon wavevectors within dynamical mean-field theory and use the results to calculate the phonon contribution to the electrical resistivity and Seebeck coefficient. Working with the Hubbard-Holstein model, we find that correlation introduces a strong frequency dependence in the electron-phonon coupling which leads to a large particle-hole asymmetry in the scattering of electrons by phonons and an unconventional sign and temperature dependence of the Seebeck coefficient, even when the electron-phonon interaction accounts for a minority of the total scattering. This trend in the Seebeck coefficient is similar to observed behavior in hole-doped cuprates, calling for further investigation of the role of strongly correlated electron-phonon coupling in real materials. 
\end{abstract}

\maketitle

\begin{figure}
    \centering
    \includegraphics[width=\linewidth]{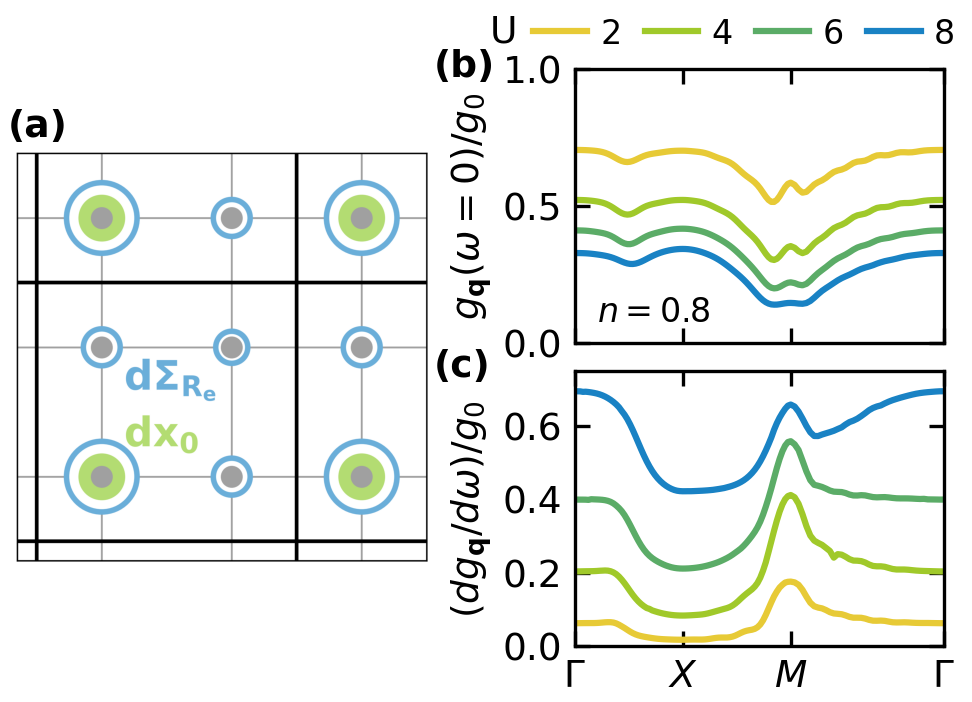}
    \caption{DMFT e-ph coupling. (a) Illustration of the supercell finite difference approach (b) Magnitude $\mathrm{Re}[g_\mathbf{q}(\omega = 0)] / g_0$ and (c) frequency dependence $(d\mathrm{Re}[g_\mathbf{q}] / d\omega|_{\omega = 0}) / g_0  $  of the $\mathbf{q}$-dependent e-ph coupling for several values of $U$ at fixed $n = 0.8$ and $T = 0.04$.}
    \label{fig:eph-coupling-supercell-q}
\end{figure}

Electron correlations both renormalize single-particle Hamiltonian parameters and introduce a dependence on electronic frequency. For example, interactions broaden electronic bands into frequency-dependent spectral functions that encode features such as quasiparticle peaks and Hubbard bands. There is increasing interest in the effect of electron-electron (e-e) interactions on the electron-phonon (e-ph) coupling in both model systems~\cite{huang_electron_phonon_2003, sangiovanni_electronphonon_2005,  kim_interplay_2006, werner_efficient_2007,johnston_determinant_2013, yam_dressing_2022,li_competing_2017, scazzola_competing_2023, coulter_electronphononcoupling_2026, giuli_ghost_2026,moghadas_dynamical_2026,lange_towards_2026, moghadas_effective_2026, prokofev_limits_2026} and real materials~\cite{yin_correlation-enhanced_2013, zhou_ab_2021, abramovitch_respective_2024, coulter_electronphononorigins_2026, wang_accurate_2026,li_electron-phonon_2019, li_unmasking_2021, giustino_electronphonon_2017,mandal_strong_2014}. 
When the e-e interactions are treated at a many-body level, the e-ph coupling, given by the response of the electron propagator to atomic displacements, will depend on electronic frequency. 
\\
\indent 
To date, many model studies have combined e-e and e-ph interactions in many-body frameworks to study phase diagrams and electron spectral functions~\cite{sangiovanni_electronphonon_2005, werner_efficient_2007,johnston_determinant_2013, li_competing_2017, scazzola_competing_2023,  coulter_electronphononcoupling_2026, giuli_ghost_2026, moghadas_dynamical_2026, lange_towards_2026}, and several materials calculations show correlation effects on the magnitude of the e-ph coupling strength~\cite{yin_correlation-enhanced_2013, li_electron-phonon_2019, li_unmasking_2021, abramovitch_respective_2024,coulter_electronphononorigins_2026, wang_accurate_2026}. However, the many-body effects encoded in the correlation-renormalized e-ph coupling and their physical consequences are much less explored.
One recent study using a frozen-phonon approach found that in moderately correlated metals the e-ph coupling has significant frequency dependence~\cite{abramovitch_electronphonon_2025}. This work considered only specific high-symmetry phonon modes, so the consequences of the correlated e-ph interaction on electronic properties, which may involve mechanisms not present in the static approximation, could not be studied.
\\
\indent
In this work, we introduce a finite difference supercell dynamical mean-field theory (DMFT) methodology that captures the frequency-dependent e-ph coupling for all wavevectors, thereby enabling analysis of the combined effect of e-e and e-ph interactions on transport. As a demonstration, we apply the methodology to  the prototypical Hubbard-Holstein model. We find a strong correlation-induced electronic frequency dependence of the e-ph coupling, giving rise to a strongly particle-hole asymmetric scattering rate. We then show that this frequency-dependent e-ph coupling can give rise to an unconventional sign and temperature dependence of the Seebeck coefficient, bearing a strong resemblance to observed behavior in cuprates~\cite{nakamura_anisotropic_1993, chang_nernst_2010, laliberte_fermisurface_2011, doiron-leyraud_hall_2013, cyr-choiniere_anisotropy_2017, collingnon_thermopower_2021, jin_positive_2021, gourgout_seebeck_2022}. Our work develops an understanding of correlation-modified e-ph coupling as a dynamical quantity with direct implications for thermoelectric transport, and insights from our findings can guide electronic structure approaches and in turn yield a more quantitative connection to experiments in cuprates and other materials.
\\
\indent
\textit{Model}\textemdash We demonstrate our method on the Hubbard-Holstein model, 
\begin{multline}
    \hat{H} = -t \sum_{\langle ij\rangle, \sigma} [c_{i\sigma}^\dagger c_{j\sigma} + h.c.]  + U\sum_{i}n_{i\uparrow}n_{i\downarrow} \\ + \omega_0 \sum_i b_i^\dagger b_i + g_0 \sum_i n_{i\sigma}(b_i^\dagger + b_i),
\end{multline}
where $t = 1$ is the nearest-neighbor electronic hopping, $U$ is the onsite Coulomb interaction, $\omega_0$ is the phonon energy, and $g_0$ is the bare e-ph coupling. We use a renormalized Fan-Migdal approach in which the combined e-e and e-ph effect on the electron Green's function is treated as the sum of a purely electronic contribution calculated in the absence of phonons and a perturbative e-ph contribution calculated with e-ph couplings and electronic structure renormalized by correlation. This approach assumes that  correlation properties such as the e-e interaction contribution to the self-energy are not renormalized by the e-ph coupling. 
This assumption is justified by previous studies of the Hubbard-Holstein model~\cite{sangiovanni_electronphonon_2005, coulter_electronphononcoupling_2026} and by the adiabatic approximation when the phonon energy is small compared to the electronic energy (we use $\omega_0 = 0.1$ throughout). Perturbative expansions in the e-ph interaction are also widely used to calculate many physical quantities in materials~\cite{giustino_electronphonon_2017}.
\\
\indent 
To solve the correlation problem, we employ DMFT \cite{georges_dmft_1996}, which may be embedded in first-principles electronic structure theories~\cite{kotliar_electronic_2006}, although we do not do this here. We use an iterated perturbation theory approximation ~\cite{georges_hubbard_1992, kajueter_new_1996, arsenault_benchmark_2012} to solve the DMFT impurity model, because it gives noise free, computationally efficient access to the electron self-energy with good accuracy compared to  numerically exact solvers~\cite{seth_triqscthyb_2016} (see End Matter). 
\\
\indent
\textit{Electron-Phonon Coupling and Scattering}\textemdash In an interacting theory the full e-ph coupling may be expressed as the sum of the bare e-ph coupling and the self-energy response to atomic displacements~\cite{giustino_electronphonon_2017,abramovitch_electronphonon_2025}. In the Born-Oppenheimer approximation, it suffices to consider the self-energy response to static atomic displacements. We use DMFT to compute the self-energy derivative via finite difference in a supercell geometry. In the Hubbard-Holstein model, there is a single orbital and phonon mode per lattice site and the bare coupling is local, so the coupling is,
\begin{equation}
    g_{\mathbf{q}}(i\omega_n) = g_0 + \sum_{\Rel} e^{-i\mathbf{q}\cdot \Rel}\frac{\partial\Sigma_{\Rel}(i\omega_n)}{\partial{x_{\Rp = 0}} },
\end{equation}
where $x_{\Rp =0}$ is the displacement of the phonon mode in units of the phonon eigendisplacement. Due to translational symmetry, only the displacements of the $\Rp = 0$ mode need to be considered. In DMFT, the self-energy is local within sites $\Rel$, and this combined with the locality of $g_0$ in the Hubbard-Holstein model means that $g_\bfq(i\omega_n)$ does not depend on the electronic wavevector $\bfk$. 
\\
\indent 
We use a supercell with perturbation corresponding to the static displacement of a phonon mode at $\Rp = 0$ (which in the Hubbard-Holstein model is a change in the $\Rel =0$ onsite energy) and evaluate the self-energy response $\partial\Sigma_{\Rel}(i\omega_n) / \partial{x_{\Rp = 0}}$ at each site using a centered finite difference. This approach is illustrated schematically in Fig.~\ref{fig:eph-coupling-supercell-q}(a).
A sufficiently large supercell (16 $\times$ 16) is used to converge the interpolated $\bfq$-dependent e-ph coupling. This convergence is shown in the Supplemental Material (SM)~\cite{supplemental}. 
\\
\indent 
The supercell approach allows for evaluating the DMFT e-ph coupling at all phonon momenta $\bfq$. We plot the coupling to electrons at the Fermi energy $g_\bfq(\omega = 0)$ on a $\bfq$-path in Fig.~\ref{fig:eph-coupling-supercell-q}(b) for several values of $U$. As expected,  Hubbard interaction decreases e-ph coupling strength relative to the bare value due to the suppression of charge disproportionation~\cite{huang_electron_phonon_2003, sangiovanni_electronphonon_2005, coulter_electronphononcoupling_2026}. Although the bare coupling $g_0$ is $\bfq$-independent in the Hubbard-Holstein model, the self-energy response induces significant $\bfq$-dependence, which expresses how an atomic displacement at one site affects the electron self-energy at a different site. The $g_\bfq$ is lowest at points which nest with the Fermi surface, which at $n = 0.8$ filling occurs near but not precisely at the $\mathbf{M}$ point. The frequency dependence of $g_\bfq$, shown in Fig.~\ref{fig:eph-coupling-supercell-q}(c),  also exhibits $\bfq$ dependence, with $dg_\bfq/d\omega|_{\omega = 0}$ being strongest at near $\mathbf{M}$ and $\mathbf{\Gamma}$ and weakest near $\mathbf{X}$.
\\
\indent 
With the e-ph coupling we calculate the e-ph contribution to the electron Green's function,
\begin{equation}
    G_\bfk(\omega) = \left[\omega + \mu - \varepsilon_\bfk - \Sigma^{\mathrm{e-e}}(\omega) - \Sigma_\bfk^{\mathrm{e-ph}}(\omega)  \right]^{-1}
\end{equation}
where $\varepsilon_\bfk$ is the band energy, $\Sigma^{\mathrm{e-e}}(\omega)$ is the DMFT electron self-energy in the absence of phonons, and $\Sigma_\bfk^{\mathrm{e-ph}}(\omega)$ is the e-ph contribution to the self-energy, which is calculated in the Fan-Migdal approximation~\cite{migdal_interaction_1958} using the correlated electron Green's function and e-ph coupling,
\begin{multline}
    \Sigma^{\mathrm{e-ph}}_\mathbf{k}(i\omega_n) = -\frac{T}{N_\mathbf{q}} \sum_\mathbf{q}\sum_{i\nu_m} g_{\mathbf{q}}(i\omega_n)G_{\mathbf{k}+\mathbf{q}}(i\omega_n + i\nu_m) \\ \times D^0_{\mathbf{q}}(i\nu_m)g_{-\mathbf{q}}(i\omega_n + i\nu_m),
    \label{eq:se-eph-matsubara}
\end{multline}

 In this work, $G$ is self-consistently updated~\cite{migdal_interaction_1958, lihm_nonperturbative_2025} and we do not consider changes to the phonon Green's function $D^0_\bfq$ or the phonon frequency which are only a few percent in the exemplary case of $U = 8$, $g_0 = 0.5$ (see SM). Importantly, because the self-energy is computed diagrammatically in reciprocal space using $\bfq$-dependent e-ph coupling, it contains the full $\bfk$ dependence of the (lowest order) e-ph contribution to self-energy. This contrasts the self-energy obtained when the e-ph interaction is included as an action in the DMFT impurity, in which the self-energy contains purely local e-e and e-ph diagrams of all orders. 
\\
\indent 
To minimize analytic continuation errors, we evaluate the e-ph contribution to self-energy using self-consistent evaluation on the Matsubara axis followed by a final evaluation on the real frequency axis (see  End Matter for details). We evaluate $\Sigma^{\mathrm{e-ph}}$ using this method on a coarse $\bfk$ grid and use Fourier interpolation to interpolate to arbitrary $\bfk$ points for transport calculations.
\\
\begin{figure}
    \centering
    \includegraphics[width=\linewidth]{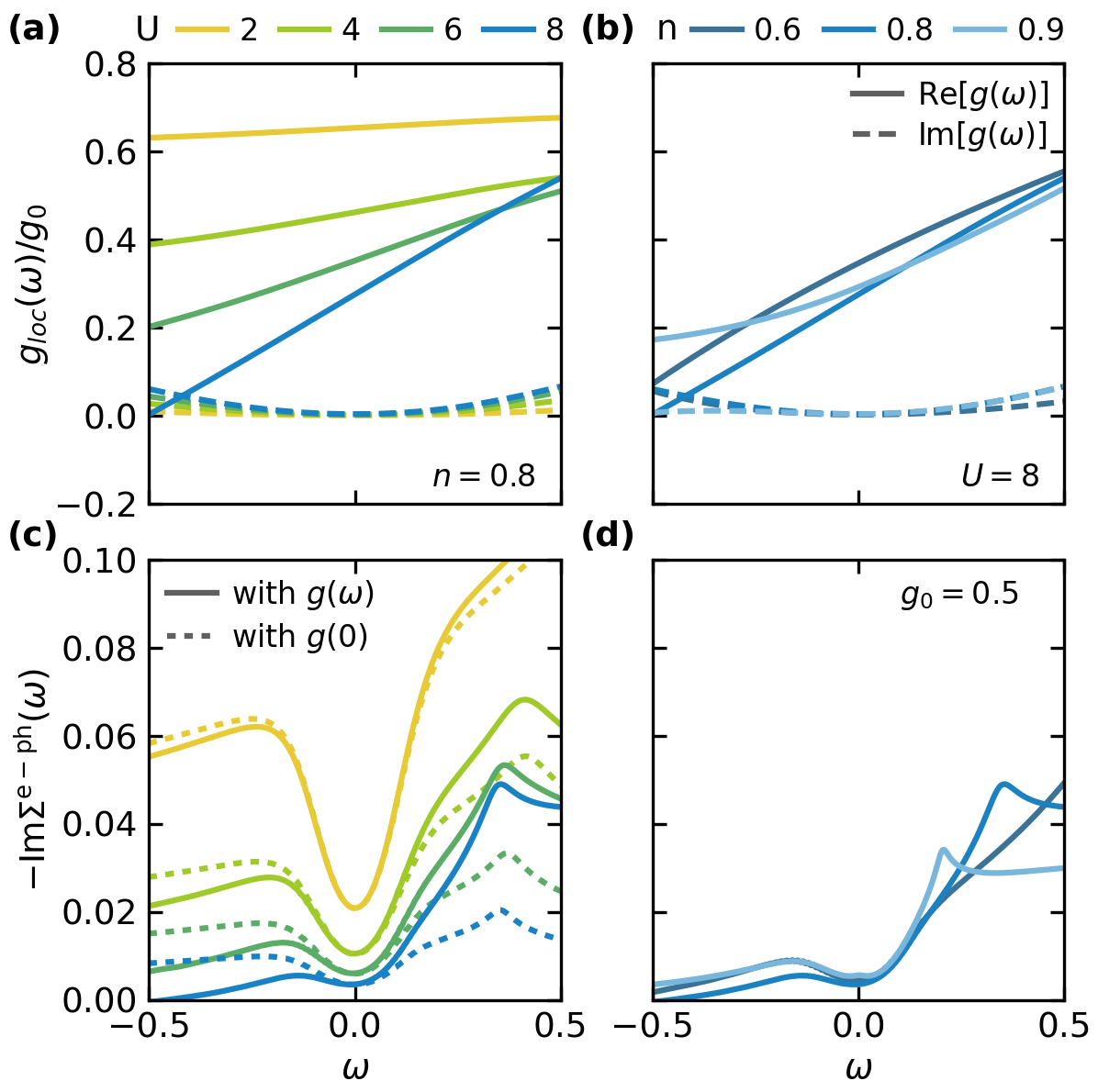}
    \caption{Frequency dependence of e-ph coupling and e-ph self-energy contribution. Frequency dependence of the local part of the e-ph coupling $\sum_{\bfq}g_{\bfq}(\omega) / (N_\bfq g_0)$ for (a) several values of $U$ at fixed $n = 0.8$ and (b) several values of $n$ at fixed $U = 8$. Imaginary part of $\Sigma^{\mathrm{e-ph}}(\omega)$ for (c) the same values of $U$ as in (a), and (d) the same values of $n$ as in (b). (c) and (d) Same as (a) and (b), but for several electronic fillings at fixed $U = 8$. All calculations are at $T = 0.04$.}
    \label{fig:freqdep-eph-coupling-imsigma}
\end{figure}
\indent 
We find that the strong dependence of $g_\bfq$ on the electronic frequency $\omega$ leads to a change in the frequency dependence of $\Sigma^{\mathrm{e-ph}}(\omega)$, including to the electron scattering.  Fig.~\ref{fig:freqdep-eph-coupling-imsigma}(a) and (c) respectively show the local (Brillouin-zone averaged) components of the e-ph coupling and scattering on the real frequency axis at several values of $U$. Although the coupling decreases in magnitude as $U$ increases, leading to a decreasing scattering rate $-\mathrm{Im}\Sigma^{\mathrm{e-ph}}(\omega)$, the frequency dependence of the coupling increases strongly. This frequency dependence is reflected in the electron scattering rate, which becomes increasingly particle-hole asymmetric at higher values of $U$, with a greater scattering rate for electrons above the Fermi energy than below. To understand the contribution of the frequency-dependent coupling to scattering, we plot the scattering calculated with a static coupling $g_\bfq(\omega = 0)$ in Fig.~\ref{fig:freqdep-eph-coupling-imsigma}(b) as dotted lines. We can see that while the frequency dependence has minimal effect on the $\omega = 0$ scattering, it strongly increases the particle-hole asymmetry of the scattering at greater values of $U$, such that it is the biggest source of particle-hole asymmetry in the e-ph scattering at $U = 6$ and $8$. We also note that both $\mathrm{Im}[g(\omega)]$ and its contribution to $\mathrm{Im}\Sigma(\omega)$ (see End Matter) are very small at low frequency.  
\\
\indent 
Because the e-ph interaction couples to the particle-hole asymmetry, it is informative to look at the dependence of the correlated e-ph coupling and scattering on the electronic filling. Fig.~\ref{fig:freqdep-eph-coupling-imsigma}(b) and (d) respectively show the local components of these quantities at several electronic fillings above and below half filling (at half filling, this model is exactly particle-hole symmetric). The frequency-dependent behavior in both quantities is maintained over a range of fillings 0.6, 0.8, and 0.9, though it is slightly weaker at 0.9. The values above half filling are particle-hole inverted versions of those below, with $\mathrm{Re}[g(\omega)] \rightarrow \mathrm{Re}[g(-\omega)]$ and $\mathrm{Im}[g(\omega)] \rightarrow -\mathrm{Im}[g(-\omega)]$. Conceptually, the frequency-dependence is linked to the connection between filling and correlation strength: the Holstein mode couples to onsite density, which increases (decreases) correlation when the site occupancy moves closer to (further from) half filling. In the hole doped case, the static and dynamic parts of the coupling cooperate above the Fermi surface and compete below, leading to the observed frequency dependence of the coupling and scattering. 
Previous work also noted this behavior for particular high symmetry modes in the infinite layer cuprate CaCuO$_2$ ~\cite{abramovitch_electronphonon_2025}.
\\
\indent
\textit{Transport}\textemdash To show the consequences of frequency-dependent e-ph coupling on a macroscopic property, we investigate the temperature-dependent electric and thermoelectric transport. We use the bubble Green-Kubo approach, which has been previously used for DMFT based conductivity and thermoelectricity calculations~\cite{haule_dynamical_2010, mravlje_thermopower_2016, deng_transport_2016}. In this approach, the resistivity $\rho$ and Seebeck coefficient $S$ are calculated from the spectral function neglecting corrections to the current-current vertex~\cite{haule_dynamical_2010}, 
\begin{eqnarray}
   T(\omega) &=& \frac{2\pi e^2}{V N_\mathbf{k}} \sum_{\mathbf{k}} \mathrm{Tr} \left[ v_{\mathbf{k}} A_{\mathbf{k}}(\omega) v_{\mathbf{k}} A_\mathbf{k}(\omega) \right]\\
    \sigma &=& \int d\omega T(\omega) \left(-\partial f / \partial \omega\right) \\
    S &=& \frac{-k_B e}{\sigma} \int d\omega T(\omega) \beta \omega \left(-\partial f / \partial \omega\right), 
\end{eqnarray}

\begin{figure}
    \centering
    \includegraphics[width=\linewidth]{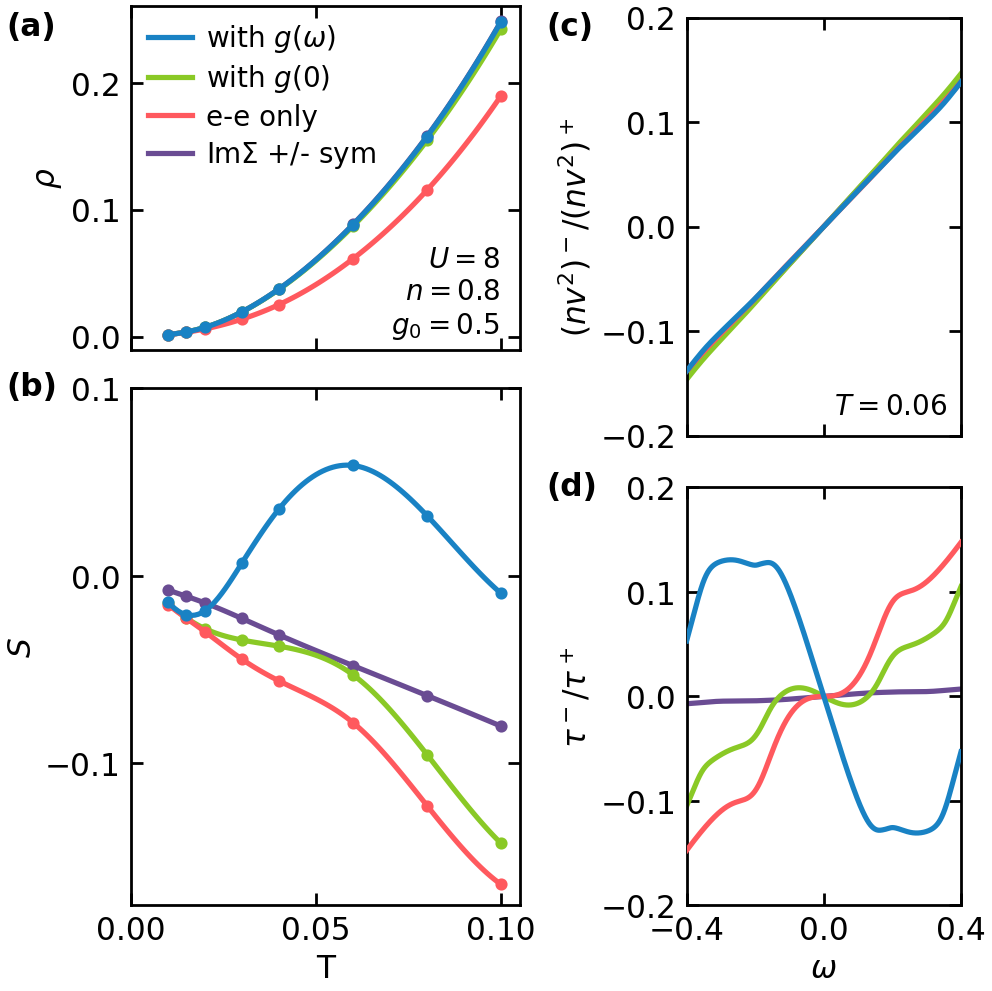}
    \caption{Transport in different approximations.  Temperature-dependent (a) resistivity and (b) Seebeck coefficient calculated with e-e interactions only or both e-e and e-ph contributions to self-energy using the full $g(\omega)$, static $g(\omega = 0)$, and with a particle-hole symmetrized scattering rate $\mathrm{Im}\Sigma^{\mathrm{+/-}}(\omega) = (\mathrm{Im}\Sigma(\omega) + \mathrm{Im}\Sigma(-\omega))/2$. Frequency-dependent transport functions show particle-hole asymmetric parts of (c) $n(\omega) \times \langle v(\omega)^2 \rangle$, capturing band structure effects, and (d) $\langle \tau(\omega) \rangle$, capturing scattering, as defined in the text.} 
    \label{fig:transport-approximations}
\end{figure}

\begin{figure*}
    \centering
    \includegraphics[width=\linewidth]{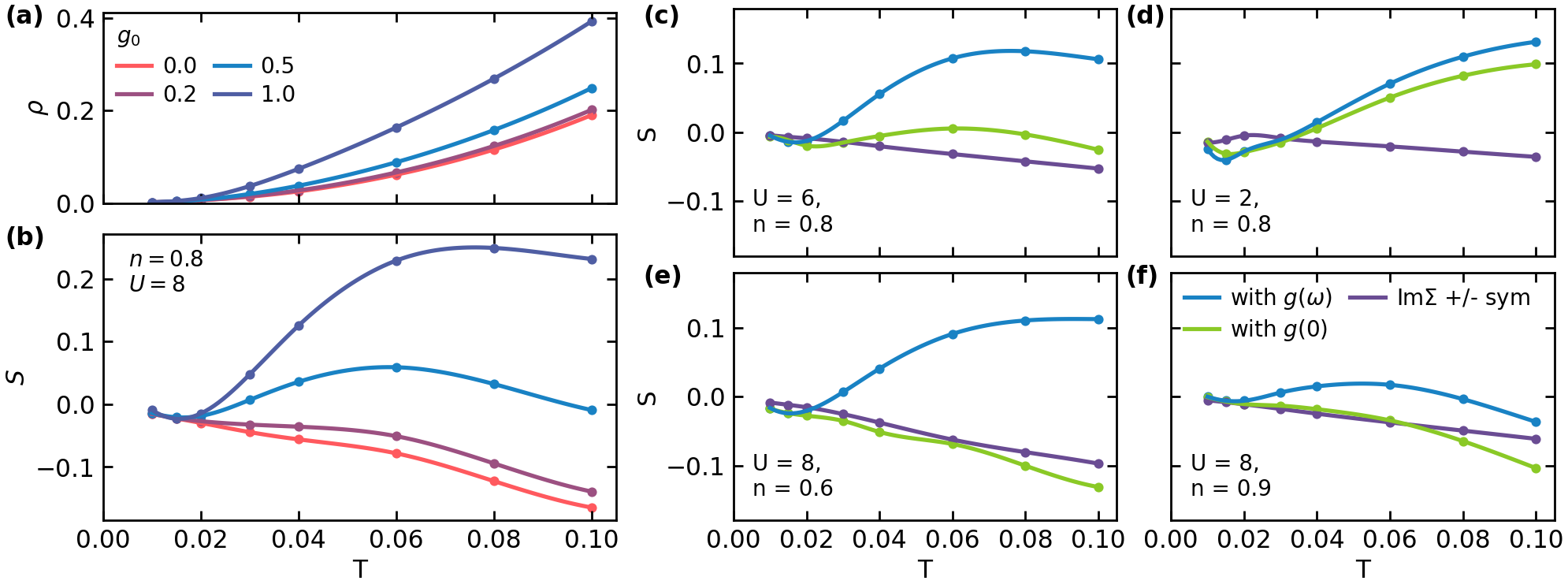}
    \caption{Dependence of transport on $g_0$, $n$, and $U$ (a) Resistivity and (b) Seebeck coefficient shown for several values of $g_0$ with fixed $U = 8$ and $n = 0.8$. Seebeck coefficient in different approximations shown for (c) $U = 6$ and $n = 0.8$, (d) $U = 2$ and $n = 0.8$, (e) $U = 8$ and $n = 0.6$, and (f) $U = 8$ and $n = 0.9$.}
    \label{fig:transport-more}
\end{figure*}

\indent 
We first show transport properties in different approximations for the case of $U = 8$, $n = 0.8$, and $g_0 = 0.5$ in Fig.~\ref{fig:transport-approximations}. Panels (a) and (b) show the resistivity and Seebeck coefficient calculated in four different approximations: the full calculation including both DMFT e-e interactions and the correlated e-ph contribution as described above, a calculation where the e-ph coupling has a static value $g_\bfq(\omega = 0)$, a calculation where the scattering rate is particle-hole symmetrized, and a calculation where the e-ph interaction is excluded entirely leaving only e-e effects. At this coupling strength, the e-e interaction accounts for $\gtrsim 70\%$ of the resistivity across the full temperature range, and the frequency dependence of $g$ has a negligible effect on resistivity. However, when fully frequency-dependent, the e-ph coupling has a remarkable effect on $S$, causing the sign of $S$ to change around $T = 0.025$ and become significantly positive as the e-ph scattering becomes thermally activated (recall $\omega_0 = 0.1$). The sign change indicates that the relative transport above and below the Fermi surface has been reversed, and defies the expectation from band structure effects of $S < 0$ below half filling. If instead the e-ph interaction is calculated with a static $g$, it has only a small positive effect on $S$ and is not strong enough to reverse the sign. In the e-e only case, $S$ is negative and nearly $T$ linear up to $T = 0.06$ and then becomes more strongly negative; this high temperature effect is also seen in the two previously mentioned curves combining e-e and e-ph interactions. If particle-hole asymmetry in the scattering is removed, $S$ is linear in temperature and none of the aforementioned curvature is present. 
\\
\indent 
To better understand the origin of the unconventional thermoelectricity, we analyze contributions to the particle-hole asymmetric transport from the density of states $n(\omega)$, effective velocity squared $v(\omega)^2$, and carrier lifetime $\tau(\omega)$ (inverse of scattering) (see SM for explicit definitions). We examine the relative particle hole asymmetry of $n(\omega)v(\omega)^2$, which quantifies band structure contributions to transport, and $\tau(\omega)$, which quantifies scattering, plotting $f^-(\omega) / f^+(\omega)$ where $f^\pm(\omega) = \frac{1}{2}(f(\omega) \pm f(-\omega))$ for each transport distribution $f$ in Fig.~\ref{fig:transport-approximations}(c) and (d) respectively. The asymmetric band structure contribution is almost unchanged by e-ph interactions, and has a positive linear frequency dependence, indicating a negative contribution to $S$. In contrast, the asymmetric lifetime contribution has an $\omega^3$ behavior with a negative contribution to $S$ if only the e-e interactions are included, but a large $\omega$ linear contribution with a positive contribution to $S$ if the fully frequency-dependent e-ph interactions are included (and a very small positive contribution if the static $g$ is used). This investigation confirms that the unconventional thermoelectricity induced by e-ph interactions is due to particle-hole asymmetric scattering primarily arising from the frequency dependence of the e-ph coupling. The $\omega$-linear asymmetry is also relevant as it enables a strong effect even at low temperatures~\cite{georges_skewed_2021}, so long as e-ph scattering is present.
\\
\indent 
To further explore unconventional thermoelectricity in the Hubbard-Holstein model, we compute transport across a range of e-ph coupling strengths, $U$ values, and electronic fillings. Fig.~\ref{fig:transport-more}(a) and (b) show $\rho$ and $S$ for a series of values of $g_0$. At $g_0 = 0.2$, the e-ph interaction contributes only a few percent of $\rho$, but has a noticeable effect on $S$. At $g_0 = 0.5$, the $\rho$ contribution is $\lesssim 30\%$ at all temperatures, but the effect on $S$ is dominant, causing a reversal in sign. At $g_0 = 1$, the e-ph interaction contributes a majority of $\rho$, and the effect in $S$ becomes very strong. These results indicate that e-ph interactions need not be a larger absolute contribution to scattering than e-e interactions to induce unconventional thermoelectricity, because e-ph scattering has a disproportionate effect on particle-hole asymmetry due to the strong frequency dependence of $g_\bfq(\omega)$. 
\\
\indent 
Fig.~\ref{fig:transport-more}(c) and (d) show temperature-dependent $S$ at $U = 6$ and $U = 2$. At $U = 6$, $S$ attains a higher positive value than at $U = 8$, which we attribute to the stronger e-ph scattering and lower e-e scattering at lower $U$. Here, the frequency dependence of $g$ is still the main effect, with the static $g$ calculation showing an increase in $S$ of about $1/3$ of the dynamical $g$ calculation. At $U = 2$, however, a similar sign change is observed but $S$ is nearly unchanged by the frequency dependence of $g$. From the particle-hole symmetrized $\mathrm{Im}\Sigma$ calculation, we can interpret this as coming from frequency dependence in the e-ph scattering from effects other than the frequency dependence of $g$. Comparing the particle-hole symmetrized $\mathrm{Im}\Sigma$ calculations at $U = 8$, $6$, and $2$, we can see that the band structure effects are stronger at higher $U$ because of the greater quasiparticle renormalization $Z$. From this comparison, we can see that Holstein-like e-ph interactions can induce unconventional thermoelectricity in both weakly and strongly correlated metallic systems, but the strong correlation case is special because the effect owes to the frequency dependence of $g$ and is strong enough to change the sign in $S$ even if it is a minority contribution to the total scattering. 
\\
\indent 
Fig.~\ref{fig:transport-more}(e) and (f) show $S$ at other electronic fillings $0.6$ and $0.9$. The trend is conceptually similar to that at $n = 0.8$ in Fig.~\ref{fig:transport-approximations}(b), but the magnitude of $S$ generally increases further away from half filling.
\\
\indent 
\textit{Discussion}\textemdash Beyond density functional theory e-e interactions both renormalize the e-ph coupling and lead to a dependence of the renormalized e-ph coupling on the electron frequency. This paper uses a model system, the Hubbard-Holstein model, to investigate  the physical consequences of the frequency dependence. The central finding is that the particle-hole asymmetry introduced by the frequency-dependent coupling can change the magnitude and even the sign of the thermopower. While the frequency-dependent renormalized coupling has both real and imaginary parts, we  find that the imaginary part of the coupling has a negligible effect on scattering,  suggesting that a correlated quasiparticle framework may be a good approximation.
\\
\indent 
Our findings are particularly interesting in the context of experiments in hole doped cuprates which have measured a change from a negative to positive Seebeck coefficient at temperatures ranging from 10-50 K~\cite{laliberte_fermisurface_2011, doiron-leyraud_hall_2013, cyr-choiniere_anisotropy_2017, collingnon_thermopower_2021, gourgout_seebeck_2022}. Although the original explanation for these observations centered on band structure effects such as Fermi surface reconstruction~\cite{chang_nernst_2010, laliberte_fermisurface_2011, doiron-leyraud_hall_2013,  cyr-choiniere_anisotropy_2017}, more recent experimental and theoretical works have suggested non-Fermi liquid scattering leading to particle-hole asymmetric relaxation times as a possible explanation~\cite{georges_skewed_2021, gourgout_seebeck_2022, jin_positive_2021,andrade_thermoelectric_2022, lunts_thermopower_2025}. We propose that correlated e-ph coupling should also be investigated as a possible source of particle-hole asymmetric scattering in these materials. The zero crossing temperature in $S$ of $\sim0.2\omega_0$ in our calculations would suggest that in the cuprates this mechanism would involve coupling to a phonon with an energy of $\sim$20 meV.
\\
\indent
More generally, this work suggests that strongly correlated e-ph coupling may be relevant to many phenomena in correlated materials which are currently poorly understood~\cite{lanzara_evidence_2001, gerber_femtosecond_2017, wang_quasiparticle_2017}, and therefore calls for the development of electronic structure methods to study e-ph interactions in materials including strong correlation effects. Extension of supercell finite difference calculations~\cite{chaput_finite_2019, togo_first_2023, poliukhin_carrier_2026} and variations of the Fan-Migdal approximation~\cite{giustino_electronphonon_2017,abramovitch_respective_2024, lihm_nonperturbative_2025} to the correlated case may be promising approaches. Therefore, our work in the Hubbard-Holstein model provides valuable insight for the development of first-principles approaches. 
\\
\section*{Acknowledgements}
The authors thank Antoine Georges, Jernej Mravlje, and Jae-mo Lihm for helpful discussions. 
The Flatiron Institute is a division of the Simons Foundation. 
\bibliography{main}

@PREAMBLE{
 "\providecommand{\noopsort}[1]{}" 
 # "\providecommand{\singleletter}[1]{#1}%" 
}

@article{werner_efficient_2007,
  title = {Efficient Dynamical Mean Field Simulation of the Holstein-Hubbard Model},
  author = {Werner, Philipp and Millis, Andrew J.},
  journal = {Phys. Rev. Lett.},
  volume = {99},
  issue = {14},
  pages = {146404},
  numpages = {4},
  year = {2007},
  month = {Oct},
  publisher = {American Physical Society},
  doi = {10.1103/PhysRevLett.99.146404},
  url = {https://link.aps.org/doi/10.1103/PhysRevLett.99.146404}
}

@article{coulter_electronphononcoupling_2026,
  title = {Electron-phonon coupling in correlated materials: Insights from the Hubbard-Holstein model},
  author = {Coulter, Jennifer and Millis, Andrew J.},
  journal = {Phys. Rev. B},
  volume = {113},
  issue = {16},
  pages = {165145},
  numpages = {9},
  year = {2026},
  month = {Apr},
  publisher = {American Physical Society},
  doi = {10.1103/3qk3-py1n},
  url = {https://link.aps.org/doi/10.1103/3qk3-py1n}
}

@article{huang_electron_phonon_2003,
  title = {Electron-phonon vertex in the two-dimensional one-band Hubbard model},
  author = {Huang, Z. B. and Hanke, W. and Arrigoni, E. and Scalapino, D. J.},
  journal = {Phys. Rev. B},
  volume = {68},
  issue = {22},
  pages = {220507},
  numpages = {4},
  year = {2003},
  month = {Dec},
  publisher = {American Physical Society},
  doi = {10.1103/PhysRevB.68.220507},
  url = {https://link.aps.org/doi/10.1103/PhysRevB.68.220507}
}

@article{giuli_ghost_2026,
  title={Ghost-RISB for Correlated Electron-Phonon Systems: Application to the Hubbard-Holstein Model},
  author={Giuli, Samuele and Campos-Lopes, Ricardo J and Moghadas, Emin and Capone, Massimo},
  journal={arXiv preprint arXiv:2608.04816},
  year={2026}
}

@article{sangiovanni_electronphonon_2005,
  title = {Electron-Phonon Interaction Close to a Mott Transition},
  author = {Sangiovanni, G. and Capone, M. and Castellani, C. and Grilli, M.},
  journal = {Phys. Rev. Lett.},
  volume = {94},
  issue = {2},
  pages = {026401},
  numpages = {4},
  year = {2005},
  month = {Jan},
  publisher = {American Physical Society},
  doi = {10.1103/PhysRevLett.94.026401},
  url = {https://link.aps.org/doi/10.1103/PhysRevLett.94.026401}
}

@article{johnston_determinant_2013,
  title={Determinant quantum Monte Carlo study of the two-dimensional single-band Hubbard-Holstein model},
  author={Johnston, S and Nowadnick, EA and Kung, YF and Moritz, B and Scalettar, RT and Devereaux, TP},
  journal={Phys. Rev. B},
  volume={87},
  number={23},
  pages={235133},
  year={2013},
  publisher={APS}
}

@article{yam_dressing_2022,
  title = {Dressing due to correlations strongly reduces the effect of electron-phonon coupling},
  author = {Yam, Yau-Chuen and Sawatzky, George A. and Berciu, Mona},
  journal = {Phys. Rev. B},
  volume = {106},
  issue = {7},
  pages = {075152},
  numpages = {11},
  year = {2022},
  month = {Aug},
  publisher = {American Physical Society},
  doi = {10.1103/PhysRevB.106.075152},
  url = {https://link.aps.org/doi/10.1103/PhysRevB.106.075152}
}

@article{scazzola_competing_2023,
  title = {Competing correlated insulators in multiorbital systems coupled to phonons},
  author = {Scazzola, Alberto and Amaricci, Adriano and Capone, Massimo},
  journal = {Phys. Rev. B},
  volume = {107},
  issue = {8},
  pages = {085131},
  numpages = {6},
  year = {2023},
  month = {Feb},
  publisher = {American Physical Society},
  doi = {10.1103/PhysRevB.107.085131},
  url = {https://link.aps.org/doi/10.1103/PhysRevB.107.085131}
}

@article{li_competing_2017,
  title = {Competing phases and orbital-selective behaviors in the two-orbital {Hubbard-Holstein} model},
  author = {Li, Shaozhi and Khatami, Ehsan and Johnston, Steven},
  journal = {Phys. Rev. B},
  volume = {95},
  issue = {12},
  pages = {121112},
  numpages = {5},
  year = {2017},
  month = {Mar},
  publisher = {American Physical Society},
  doi = {10.1103/PhysRevB.95.121112},
  url = {https://link.aps.org/doi/10.1103/PhysRevB.95.121112}
}

@article{kim_interplay_2006,
  title = {Interplay between local electron correlation and {Janh-Teller} electron-phonon interaction},
  author = {Kim, Choong H. and Lee, Hyun C.},
  journal = {Phys. Rev. B},
  volume = {73},
  issue = {11},
  pages = {113109},
  numpages = {4},
  year = {2006},
  month = {Mar},
  publisher = {American Physical Society},
  doi = {10.1103/PhysRevB.73.113109},
  url = {https://link.aps.org/doi/10.1103/PhysRevB.73.113109}
}

@article{moghadas_effective_2026,
  title = {Effective Enhancement of the Electron-Phonon Coupling Driven by Nonperturbative Electronic Density Fluctuations},
  author = {Moghadas, E. and Reitner, M. and Wehling, T. and Sangiovanni, G. and Ciuchi, S. and Toschi, A.},
  journal = {Phys. Rev. Lett.},
  volume = {136},
  issue = {12},
  pages = {126502},
  numpages = {11},
  year = {2026},
  month = {Mar},
  publisher = {American Physical Society},
  doi = {10.1103/ld8v-qpf8},
  url = {https://link.aps.org/doi/10.1103/ld8v-qpf8}
}

@article{moghadas_dynamical_2026,
  title={Dynamical vertex approximation for retarded interactions: Application to the Hubbard-Holstein model},
  author={Moghadas, Emin and Giuli, Samuele and Capone, Massimo and Toschi, Alessandro},
  journal={arXiv preprint arXiv:2610.08512},
  year={2026}
}

@article{prokofev_limits_2026,
  title = {Limits of Validity for Migdal-Eliashberg Theory: Role of Polarons and Bipolarons},
  author = {Prokof'ev, Nikolay and Esterlis, Ilya and Abanov, Artem and Chubukov, Andrey},
  journal = {Phys. Rev. Lett.},
  volume = {137},
  issue = {9},
  pages = {096501},
  numpages = {9},
  year = {2026},
  month = {Aug},
  publisher = {American Physical Society},
  doi = {10.1103/zd4s-cgnj},
  url = {https://link.aps.org/doi/10.1103/zd4s-cgnj}
}

@article{lange_towards_2026,
  title = {Towards effective models for low-dimensional cuprates: From ground-state Hamiltonian reconstruction to spectral functions},
  author = {Lange, Hannah and Blatz, Tizian and Schollw{\"o}ck, Ulrich and Paeckel, Sebastian and Bohrdt, Annabelle},
  journal = {Phys. Rev. B},
  volume = {113},
  issue = {7},
  pages = {075153},
  numpages = {7},
  year = {2026},
  month = {Feb},
  publisher = {American Physical Society},
  doi = {10.1103/n2ql-32n3},
  url = {https://link.aps.org/doi/10.1103/n2ql-32n3}
}

@article{andrade_thermoelectric_2022,
  title = {Thermoelectric transport properties of gapless pinned charge density waves},
  author = {Andrade, Tomas and Krikun, Alexander},
  journal = {Phys. Rev. B},
  volume = {106},
  issue = {4},
  pages = {L041118},
  numpages = {8},
  year = {2022},
  month = {Jul},
  publisher = {American Physical Society},
  doi = {10.1103/PhysRevB.106.L041118},
  url = {https://link.aps.org/doi/10.1103/PhysRevB.106.L041118}
}

@article{georges_skewed_2021,
  title = {Skewed non-Fermi liquids and the Seebeck effect},
  author = {Georges, Antoine and Mravlje, Jernej},
  journal = {Phys. Rev. Res.},
  volume = {3},
  issue = {4},
  pages = {043132},
  numpages = {12},
  year = {2021},
  month = {Nov},
  publisher = {American Physical Society},
  doi = {10.1103/PhysRevResearch.3.043132},
  url = {https://link.aps.org/doi/10.1103/PhysRevResearch.3.043132}
}

@article{lunts_thermopower_2025,
  title = {Thermopower across Fermi-volume-changing quantum phase transitions without translational symmetry breaking},
  author = {Lunts, Peter and Patel, Aavishkar A. and Sachdev, Subir},
  journal = {Phys. Rev. B},
  volume = {111},
  issue = {24},
  pages = {245151},
  numpages = {14},
  year = {2025},
  month = {Jun},
  publisher = {American Physical Society},
  doi = {10.1103/3639-byq1},
  url = {https://link.aps.org/doi/10.1103/3639-byq1}
}

@article{abramovitch_electronphonon_2025,
  title = {Electron-phonon coupling in correlated metals: A dynamical mean-field theory study},
  author = {Abramovitch, David J. and Coulter, Jennifer and Beck, Sophie and Millis, Andrew},
  journal = {Phys. Rev. B},
  volume = {112},
  issue = {7},
  pages = {075113},
  numpages = {15},
  year = {2025},
  month = {Aug},
  publisher = {American Physical Society},
  doi = {10.1103/467t-z5b2},
  url = {https://link.aps.org/doi/10.1103/467t-z5b2}
}

@article{mandal_strong_2014,
	title = {Strong pressure-dependent electron-phonon coupling in {FeSe}},
	volume = {89},
	issn = {1098-0121, 1550-235X},
	url = {https://link.aps.org/doi/10.1103/PhysRevB.89.220502},
	doi = {10.1103/PhysRevB.89.220502},
	number = {22},
	urldate = {2023-02-18},
	journal = {Phys. Rev. B},
	author = {Mandal, Subhasish and Cohen, R. E. and Haule, K.},
	month = jun,
	year = {2014},
	pages = {220502}
}

@article{li_electron-phonon_2019,
  title = {Electron-Phonon Coupling from Ab Initio Linear-Response Theory within the {GW} Method: Correlation-Enhanced Interactions and Superconductivity in {Ba$_{1-x}$K$_x$BiO$_3$}},
  author = {Li, Zhenglu and Antonius, Gabriel and Wu, Meng and da Jornada, Felipe H. and Louie, Steven G.},
  journal = {Phys. Rev. Lett.},
  volume = {122},
  issue = {18},
  pages = {186402},
  numpages = {6},
  year = {2019},
  month = {May},
  publisher = {American Physical Society},
  doi = {10.1103/PhysRevLett.122.186402},
  url = {https://doi.org/10.1103/PhysRevLett.122.186402}
}

@article{li_unmasking_2021,
	title = {Unmasking the {Origin} of {Kinks} in the {Photoemission} {Spectra} of {Cuprate} {Superconductors}},
	volume = {126},
	issn = {0031-9007, 1079-7114},
	url = {https://link.aps.org/doi/10.1103/PhysRevLett.126.146401},
	doi = {10.1103/PhysRevLett.126.146401},
	number = {14},
	urldate = {2022-08-23},
	journal = {Phys. Rev. Lett.},
	author = {Li, Zhenglu and Wu, Meng and Chan, Yang-Hao and Louie, Steven G.},
	month = apr,
	year = {2021},
	pages = {146401}
}

@article{yin_correlation-enhanced_2013,
	title = {Correlation-{Enhanced} {Electron}-{Phonon} {Coupling}: {Applications} of {GW} and {Screened} {Hybrid} {Functional} to {Bismuthates}, {Chloronitrides}, and {Other} {High}- {T$_c$} {Superconductors}},
	volume = {3},
	issn = {2160-3308},
	shorttitle = {Correlation-{Enhanced} {Electron}-{Phonon} {Coupling}},
	url = {https://link.aps.org/doi/10.1103/PhysRevX.3.021011},
	doi = {10.1103/PhysRevX.3.021011},
	number = {2},
	urldate = {2022-10-21},
	journal = {Phys. Rev. X},
	author = {Yin, Z. P. and Kutepov, A. and Kotliar, G.},
	month = may,
	year = {2013},
	pages = {021011}
}

@article{abramovitch_respective_2024,
  title = {Respective Roles of Electron-Phonon and Electron-Electron Interactions in the Transport and Quasiparticle Properties of ${\mathrm{SrVO}}_{3}$},
  author = {Abramovitch, David J. and Mravlje, Jernej and Zhou, Jin-Jian and Georges, Antoine and Bernardi, Marco},
  journal = {Phys. Rev. Lett.},
  volume = {133},
  issue = {18},
  pages = {186501},
  numpages = {7},
  year = {2024},
  month = {Oct},
  publisher = {American Physical Society},
  doi = {10.1103/PhysRevLett.133.186501},
  url = {https://link.aps.org/doi/10.1103/PhysRevLett.133.186501}
}

@article{coulter_electronphononorigins_2026,
  title = {Electron-Phonon Origins of Unconventional Resistivity in Moderately Correlated Perovskite Oxides},
  author = {Coulter, Jennifer and Kugler, Fabian B. and LaBollita, Harrison and Georges, Antoine and Dreyer, Cyrus E.},
  journal = {Phys. Rev. Lett.},
  volume = {136},
  issue = {21},
  pages = {216301},
  numpages = {9},
  year = {2026},
  month = {May},
  publisher = {American Physical Society},
  doi = {10.1103/vjb8-qghf},
  url = {https://link.aps.org/doi/10.1103/vjb8-qghf}
}

@article{wang_accurate_2026,
  title = {Accurate Electron-Phonon Interactions from Advanced Density Functional Theory},
  author = {Wang, Yanyong and Engel, Manuel and Lane, Christopher and Zhang, Yubo and Miranda, Henrique and Hou, Lin and Barbiellini, Bernardo and Markiewicz, Robert S. and Zhu, Jian-Xin and Kresse, Georg and Bansil, Arun and Sun, Jianwei and Zhang, Ruiqi},
  journal = {PRX Energy},
  volume = {5},
  issue = {1},
  pages = {013002},
  numpages = {18},
  year = {2026},
  month = {Jan},
  publisher = {American Physical Society},
  doi = {10.1103/w56r-f5yy},
  url = {https://link.aps.org/doi/10.1103/w56r-f5yy}
}

@article{zhou_ab_2021,
  title={Ab initio electron-phonon interactions in correlated electron systems},
  author={Zhou, Jin-Jian and Park, Jinsoo and Timrov, Iurii and Floris, Andrea and Cococcioni, Matteo and Marzari, Nicola and Bernardi, Marco},
  journal={Phys. Rev. Lett.},
  volume={127},
  number={12},
  pages={126404},
  year={2021},
  publisher={APS}
}

@article{mravlje_thermopower_2016,
  title = {Thermopower and Entropy: Lessons from $\mathrm{Sr}_{2}\mathrm{RuO}_{4}$},
  author = {Mravlje, Jernej and Georges, Antoine},
  journal = {Phys. Rev. Lett.},
  volume = {117},
  issue = {3},
  pages = {036401},
  numpages = {5},
  year = {2016},
  month = {Jul},
  publisher = {American Physical Society},
  doi = {10.1103/PhysRevLett.117.036401},
  url = {https://link.aps.org/doi/10.1103/PhysRevLett.117.036401}
}

@article{haule_dynamical_2010,
  title = {Dynamical mean-field theory within the full-potential methods: Electronic structure of $\mathrm{CeIrIn}_{5}$, $\mathrm{CeCoIn}_{5}$, and $\mathrm{CeRhIn}_{5}$},
  author = {Haule, Kristjan and Yee, Chuck-Hou and Kim, Kyoo},
  journal = {Phys. Rev. B},
  volume = {81},
  issue = {19},
  pages = {195107},
  numpages = {30},
  year = {2010},
  month = {May},
  publisher = {American Physical Society},
  doi = {10.1103/PhysRevB.81.195107},
  url = {https://link.aps.org/doi/10.1103/PhysRevB.81.195107}
}

@article{deng_transport_2016,
  title = {Transport Properties of Metallic Ruthenates: A $\mathrm{DFT}+\mathrm{DMFT}$ Investigation},
  author = {Deng, Xiaoyu and Haule, Kristjan and Kotliar, Gabriel},
  journal = {Phys. Rev. Lett.},
  volume = {116},
  issue = {25},
  pages = {256401},
  numpages = {6},
  year = {2016},
  month = {Jun},
  publisher = {American Physical Society},
  doi = {10.1103/PhysRevLett.116.256401},
  url = {https://link.aps.org/doi/10.1103/PhysRevLett.116.256401}
}

@article{gerber_femtosecond_2017,
	title = {Femtosecond electron-phonon lock-in by photoemission and x-ray free-electron laser},
	volume = {357},
	issn = {0036-8075, 1095-9203},
	url = {https://www.science.org/doi/10.1126/science.aak9946},
	doi = {10.1126/science.aak9946},
	number = {6346},
	urldate = {2023-12-11},
	journal = {Science},
	author = {Gerber, S. and Yang, S.-L. and Zhu, D. and Soifer, H. and Sobota, J. A. and Rebec, S. and Lee, J. J. and Jia, T. and Moritz, B. and Jia, C. and Gauthier, A. and Li, Y. and Leuenberger, D. and Zhang, Y. and Chaix, L. and Li, W. and Jang, H. and Lee, J.-S. and Yi, M. and Dakovski, G. L. and Song, S. and Glownia, J. M. and Nelson, S. and Kim, K. W. and Chuang, Y.-D. and Hussain, Z. and Moore, R. G. and Devereaux, T. P. and Lee, W.-S. and Kirchmann, P. S. and Shen, Z.-X.},
	month = jul,
	year = {2017},
	pages = {71--75}
}

@article{lanzara_evidence_2001,
  title={Evidence for ubiquitous strong electron--phonon coupling in high-temperature superconductors},
  author={Lanzara, A and Bogdanov, PV and Zhou, XJ and Kellar, SA and Feng, DL and Lu, ED and Yoshida, Teppei and Eisaki, H and Fujimori, Atsushi and Kishio, Kohji and others},
  journal={Nature},
  volume={412},
  number={6846},
  pages={510--514},
  year={2001},
  url={https://doi.org/10.1038/35087518},
  doi={10.1038/35087518},
  publisher={Nature Publishing Group UK London}
}

@article{wang_quasiparticle_2017,
  title={Quasiparticle interference and strong electron--mode coupling in the quasi-one-dimensional bands of $\mathrm{Sr}_2\mathrm{RuO}_4$},
  author={Wang, Zhenyu and Walkup, Daniel and Derry, Philip and Scaffidi, Thomas and Rak, Melinda and Vig, Sean and Kogar, Anshul and Zeljkovic, Ilija and Husain, Ali and Santos, Luiz H and others},
  journal={Nat. Phys.},
  volume={13},
  number={8},
  pages={799--805},
  year={2017},
  publisher={Nature Publishing Group UK London}
}

@article{nakamura_anisotropic_1993,
  title={Anisotropic transport properties of single-crystal $\mathrm{La}_{2-x}\mathrm{Sr}_x \mathrm{CuO}_4$: Evidence for the dimensional crossover},
  author={Nakamura, Y and Uchida, S},
  journal={Phys. Rev. B},
  volume={47},
  number={13},
  pages={8369},
  year={1993},
  publisher={APS}
}

@article{chang_nernst_2010,
  title = {Nernst and Seebeck Coefficients of the Cuprate Superconductor $\mathrm{YBa}_{2}\mathrm{Cu}_{3}\mathrm{O}_{6.67}$: A Study of Fermi Surface Reconstruction},
  author = {Chang, J. and Daou, R. and Proust, Cyril and LeBoeuf, David and Doiron-Leyraud, Nicolas and Lalibert{\'e}, Francis and Pingault, B. and Ramshaw, B. J. and Liang, Ruixing and Bonn, D. A. and Hardy, W. N. and Takagi, H. and Antunes, A. B. and Sheikin, I. and Behnia, K. and Taillefer, Louis},
  journal = {Phys. Rev. Lett.},
  volume = {104},
  issue = {5},
  pages = {057005},
  numpages = {4},
  year = {2010},
  month = {Feb},
  publisher = {American Physical Society},
  doi = {10.1103/PhysRevLett.104.057005},
  url = {https://link.aps.org/doi/10.1103/PhysRevLett.104.057005}
}

@article{laliberte_fermisurface_2011,
  title={Fermi-surface reconstruction by stripe order in cuprate superconductors},
  author={Lalibert{\'e}, Francis and Chang, J and Doiron-Leyraud, Nicolas and Hassinger, E and Daou, R and Rondeau, M and Ramshaw, BJ and Liang, R and Bonn, DA and Hardy, WN and others},
  journal={Nat. Commun.},
  volume={2},
  number={1},
  pages={432},
  year={2011},
  publisher={Nature Publishing Group UK London}
}

@article{gourgout_seebeck_2022,
  title = {Seebeck Coefficient in a Cuprate Superconductor: Particle-Hole Asymmetry in the Strange Metal Phase and Fermi Surface Transformation in the Pseudogap Phase},
  author = {Gourgout, A. and Grissonnanche, G. and Lalibert\'e, F. and Ataei, A. and Chen, L. and Verret, S. and Zhou, J.-S. and Mravlje, J. and Georges, A. and Doiron-Leyraud, N. and Taillefer, Louis},
  journal = {Phys. Rev. X},
  volume = {12},
  issue = {1},
  pages = {011037},
  numpages = {14},
  year = {2022},
  month = {Feb},
  publisher = {American Physical Society},
  doi = {10.1103/PhysRevX.12.011037},
  url = {https://link.aps.org/doi/10.1103/PhysRevX.12.011037}
}

@article{cyr-choiniere_anisotropy_2017,
  title = {Anisotropy of the {Seebeck} Coefficient in the Cuprate Superconductor {YBa$_{2}$Cu$_{3}$O$_{y}$}: Fermi-Surface Reconstruction by Bidirectional Charge Order},
  author = {Cyr-Choini\`ere, O. and Badoux, S. and Grissonnanche, G. and Michon, B. and Afshar, S. A. A. and Fortier, S. and LeBoeuf, D. and Graf, D. and Day, J. and Bonn, D. A. and Hardy, W. N. and Liang, R. and Doiron-Leyraud, N. and Taillefer, Louis},
  journal = {Phys. Rev. X},
  volume = {7},
  issue = {3},
  pages = {031042},
  numpages = {8},
  year = {2017},
  month = {Sep},
  publisher = {American Physical Society},
  doi = {10.1103/PhysRevX.7.031042},
  url = {https://link.aps.org/doi/10.1103/PhysRevX.7.031042}
}

@article{doiron-leyraud_hall_2013,
  title = {{Hall, Seebeck, and Nernst} Coefficients of Underdoped {HgBa$_{2}$CuO$_{4+\ensuremath{\delta}}$}: Fermi-Surface Reconstruction in an Archetypal Cuprate Superconductor},
  author = {Doiron-Leyraud, Nicolas and Lepault, S. and Cyr-Choini\`ere, O. and Vignolle, B. and Grissonnanche, G. and Lalibert\'e, F. and Chang, J. and Bari\ifmmode \check{s}\else \v{s}\fi{}i\ifmmode \acute{c}\else \'{c}\fi{}, N. and Chan, M. K. and Ji, L. and Zhao, X. and Li, Y. and Greven, M. and Proust, C. and Taillefer, Louis},
  journal = {Phys. Rev. X},
  volume = {3},
  issue = {2},
  pages = {021019},
  numpages = {7},
  year = {2013},
  month = {Jun},
  publisher = {American Physical Society},
  doi = {10.1103/PhysRevX.3.021019},
  url = {https://link.aps.org/doi/10.1103/PhysRevX.3.021019}
}

@article{collingnon_thermopower_2021,
  title = {Thermopower across the phase diagram of the cuprate $\mathrm{La}_{1.6-x}\mathrm{Nd}_{0.4}\mathrm{Sr}_{x}\mathrm{CuO}_{4}$: Signatures of the pseudogap and charge density wave phases},
  author = {Collignon, C. and Ataei, A. and Gourgout, A. and Badoux, S. and Lizaire, M. and Legros, A. and Licciardello, S. and Wiedmann, S. and Yan, J.-Q. and Zhou, J.-S. and Ma, Q. and Gaulin, B. D. and Doiron-Leyraud, Nicolas and Taillefer, Louis},
  journal = {Phys. Rev. B},
  volume = {103},
  issue = {15},
  pages = {155102},
  numpages = {9},
  year = {2021},
  month = {Apr},
  publisher = {American Physical Society},
  doi = {10.1103/PhysRevB.103.155102},
  url = {https://link.aps.org/doi/10.1103/PhysRevB.103.155102}
}

@article{jin_positive_2021,
author = {Jin ,Hao and Narduzzo ,Alessandro and Nohara ,Minoru and Takagi ,Hidenori and Hussey ,N. E. and Behnia ,Kamran},
title = {Positive Seebeck Coefficient in Highly Doped $\mathrm{La}_{2-x}\mathrm{Sr}_x\mathrm{CuO}_4$ (x=0.33); Its Origin and Implication},
journal = {J. Phys. Soc. Jpn.},
volume = {90},
number = {5},
pages = {053702},
year = {2021},
doi = {10.7566/JPSJ.90.053702},
URL = {https://doi.org/10.7566/JPSJ.90.053702}}

@article{parcollet_triqs_2015,
title = {{TRIQS}: A toolbox for research on interacting quantum systems},
journal = {Comput. Phys. Commun.},
volume = {196},
pages = {398-415},
year = {2015},
issn = {0010-4655},
doi = {https://doi.org/10.1016/j.cpc.2015.04.023},
url = {https://www.sciencedirect.com/science/article/pii/S0010465515001666},
author = {Olivier Parcollet and Michel Ferrero and Thomas Ayral and Hartmut Hafermann and Igor Krivenko and Laura Messio and Priyanka Seth},
}

@article{seth_triqscthyb_2016,
title = {{TRIQS/CTHYB}: A continuous-time quantum {Monte Carlo} hybridisation expansion solver for quantum impurity problems},
journal = {Comput. Phys. Commun.},
volume = {200},
pages = {274-284},
year = {2016},
issn = {0010-4655},
doi = {https://doi.org/10.1016/j.cpc.2015.10.023},
url = {https://www.sciencedirect.com/science/article/pii/S001046551500404X},
author = {Priyanka Seth and Igor Krivenko and Michel Ferrero and Olivier Parcollet}
}

@article{kavokine_ctseg_2025,
  title={CTSEG: A segment picture quantum impurity solver based on TRIQS},
  author={Kavokine, Nikita and Lu, Hao and Ayral, Thomas and Ferrero, Michel and Wentzell, Nils and Parcollet, Olivier},
  journal={Journal of Open Source Software},
  volume={10},
  number={109},
  pages={7425},
  year={2025}
}

@article{georges_dmft_1996,
  title = {Dynamical mean-field theory of strongly correlated fermion systems and the limit of infinite dimensions},
  author = {Georges, Antoine and Kotliar, Gabriel and Krauth, Werner and Rozenberg, Marcelo J.},
  journal = {Rev. Mod. Phys.},
  volume = {68},
  issue = {1},
  pages = {13--125},
  numpages = {0},
  year = {1996},
  month = {Jan},
  publisher = {American Physical Society},
  doi = {10.1103/RevModPhys.68.13},
  url = {https://link.aps.org/doi/10.1103/RevModPhys.68.13}
}

@article{kotliar_electronic_2006,
  title = {Electronic structure calculations with dynamical mean-field theory},
  author = {Kotliar, G. and Savrasov, S. Y. and Haule, K. and Oudovenko, V. S. and Parcollet, O. and Marianetti, C. A.},
  journal = {Rev. Mod. Phys.},
  volume = {78},
  issue = {3},
  pages = {865--951},
  numpages = {0},
  year = {2006},
  month = {Aug},
  publisher = {American Physical Society},
  doi = {10.1103/RevModPhys.78.865},
  url = {https://link.aps.org/doi/10.1103/RevModPhys.78.865}
}

@article{migdal_interaction_1958,
  title={Interaction between electrons and lattice vibrations in a normal metal},
  author={Migdal, AB},
  journal={Sov. Phys. JETP},
  volume={7},
  number={6},
  pages={996--1001},
  year={1958}
}

@article{giustino_electronphonon_2017,
  title = {Electron-phonon interactions from first principles},
  author = {Giustino, Feliciano},
  journal = {Rev. Mod. Phys.},
  volume = {89},
  issue = {1},
  pages = {015003},
  numpages = {63},
  year = {2017},
  month = {Feb},
  publisher = {American Physical Society},
  doi = {10.1103/RevModPhys.89.015003},
  url = {https://link.aps.org/doi/10.1103/RevModPhys.89.015003}
}

@article{lihm_nonperturbative_2025,
  title = {Nonperturbative Self-Consistent Electron-Phonon Spectral Functions and Transport},
  author = {Lihm, Jae-Mo and Ponc\'e, Samuel},
  journal = {Phys. Rev. Lett.},
  volume = {134},
  issue = {18},
  pages = {186401},
  numpages = {11},
  year = {2025},
  month = {May},
  publisher = {American Physical Society},
  doi = {10.1103/PhysRevLett.134.186401},
  url = {https://link.aps.org/doi/10.1103/PhysRevLett.134.186401}
}

@article{togo_first_2023,
  title={First-principles phonon calculations with phonopy and phono3py},
  author={Togo, Atsushi},
  journal={J. Phys. Soc. Jpn},
  volume={92},
  number={1},
  pages={012001},
  year={2023},
  publisher={The Physical Society of Japan}
}

@article{chaput_finite_2019,
  title = {Finite-displacement computation of the electron-phonon interaction within the projector augmented-wave method},
  author = {Chaput, L. and Togo, Atsushi and Tanaka, Isao},
  journal = {Phys. Rev. B},
  volume = {100},
  issue = {17},
  pages = {174304},
  numpages = {19},
  year = {2019},
  month = {Nov},
  publisher = {American Physical Society},
  doi = {10.1103/PhysRevB.100.174304},
  url = {https://link.aps.org/doi/10.1103/PhysRevB.100.174304}}

@article{poliukhin_carrier_2026,
  title={Carrier mobilities and electron-phonon interactions beyond DFT},
  author={Poliukhin, Aleksandr and Colonna, Nicola and Libbi, Francesco and Ponc{\'e}, Samuel and Marzari, Nicola},
  journal={npj Comput. Mater.},
  volume={12},
  number={1},
  pages={151},
  year={2026},
  publisher={Nature Publishing Group UK London}
}

@article{georges_hubbard_1992,
  title = {Hubbard model in infinite dimensions},
  author = {Georges, Antoine and Kotliar, Gabriel},
  journal = {Phys. Rev. B},
  volume = {45},
  issue = {12},
  pages = {6479--6483},
  numpages = {0},
  year = {1992},
  month = {Mar},
  publisher = {American Physical Society},
  doi = {10.1103/PhysRevB.45.6479},
  url = {https://link.aps.org/doi/10.1103/PhysRevB.45.6479}
}

@article{arsenault_benchmark_2012,
  title = {Benchmark of a modified iterated perturbation theory approach on the fcc lattice at strong coupling},
  author = {Arsenault, Louis-Fran{\ifmmode \mbox{\c{c}}\else \c{c}\fi{}}ois and S{\'e}mon, Patrick and Tremblay, A.-M. S.},
  journal = {Phys. Rev. B},
  volume = {86},
  issue = {8},
  pages = {085133},
  numpages = {16},
  year = {2012},
  month = {Aug},
  publisher = {American Physical Society},
  doi = {10.1103/PhysRevB.86.085133},
  url = {https://link.aps.org/doi/10.1103/PhysRevB.86.085133}
}

@article{kajueter_new_1996,
  title = {New Iterative Perturbation Scheme for Lattice Models with Arbitrary Filling},
  author = {Kajueter, Henrik and Kotliar, Gabriel},
  journal = {Phys. Rev. Lett.},
  volume = {77},
  issue = {1},
  pages = {131--134},
  numpages = {0},
  year = {1996},
  month = {Jul},
  publisher = {American Physical Society},
  doi = {10.1103/PhysRevLett.77.131},
  url = {https://link.aps.org/doi/10.1103/PhysRevLett.77.131}
}

@misc{supplemental,
title = {See Supplemental Material at (link) for convergence of the supercell finite difference calculations, real part of the e-ph contribution to electron self-energy, and e-ph effect on phonon energy.}
}

\newpage

\section*{End Matter}
\textit{Calculation of e-ph contribution to self-energy}\textemdash
We evaluate the e-ph contribution to the electron self-energy with a self-consistent $GD^0$ approximation. 
On the Matsubara axis, this self-energy is given by Eq.~\ref{eq:se-eph-matsubara}
Because the Born-Oppenheimer approximation is used when calculating the e-ph coupling, $g_\bfq(i\omega_n)$ depends on only the electronic frequency. In this work, we set this frequency equal to the incoming electron frequency of the vertex, therefore, the equation above involves $g_{\bfq}(i\omega_n)$ and $g_{-\mathbf{q}}(i\omega_n + i\nu_m)$ respectively. Future work should investigate this approximation with an e-ph coupling which depends on both electron and phonon frequency. 
\\
\indent 
To obtain the e-ph contribution to self-energy on the real frequency axis, we can either evaluate Eq.~\ref{eq:se-eph-matsubara} on the Matsubara axis and perform analytical continuation (AC) or use AC on the components and evaluate on the real axis. 
Evaluation on the Matsubara axis is conceptually simpler and yields the full $i\omega_n$-dependent real and imaginary parts of $\Sigma^{\mathrm{e-ph}}$. We perform this calculation by evaluating the $i\nu_n$ convolution as the Fourier transform of a $\tau$-dependent quantity
\begin{multline}
     \Sigma^{\mathrm{e-ph}}_\mathbf{k}(i\omega_n) =  -\frac{1}{N_\mathbf{q}}\sum_\mathbf{q} g_{\mathbf{q}}(i\omega_n) \times \\ \int d\tau e^{i\omega_n \tau} [g_{-\mathbf{q}}G_{\mathbf{k}+\mathbf{q}}](\tau) D_{\mathbf{q}}(-\tau).
\end{multline}
However, the subsequent AC can produce small unphysical features in $\Sigma(\omega)$. Particularly concerning are features in $\mathrm{Im}\Sigma(\omega)$ at low $\omega$ and low $T$, which can effect transport. 
The accuracy of $\mathrm{Im}\Sigma(\omega)$ can be improved if it is evaluated directly on the real frequency axis after self-consistency has been reached, using forms of $G_\bfk$ and $g_{\bfq}$ from AC (which have slower $\omega$ dependence) and exact forms of $D^0$ and the thermal factors (which give rise to the strong frequency dependence at low temperature). To do this, we first write 
\begin{equation} 
[G_{\mathbf{k}+\mathbf{q}}g_{-\mathbf{q}}](z) = \int d\omega \frac{A'(\omega)}{z - \omega}
\end{equation}
where $A'(\omega) = -\frac{1}{\pi}\mathrm{Im}\{[G_{\mathbf{k}+\mathbf{q}}g_{ -\mathbf{q}}](\omega)\}$ (We evaluate this term from the real frequency $g_{-\bfq}(\omega)$ and $\Sigma_{\bfk + \bfq}(\omega)$ from AC, rather than performing AC on a spectral function which may be sharply peaked). If we then substitute this into Eq.~\ref{eq:se-eph-matsubara} and use contour integration (in analogy to deriving the standard Matsubara self-energy), we get
\begin{multline}
    \Sigma_{\mathbf{k}}(\omega) = \frac{1}{N_\mathbf{q}}\sum_{\mathbf{q}} g_{\mathbf{q}}(\omega) \int d\omega' A'_{\mathbf{k}+\mathbf{q}}(\omega') \\ \times \left[ \frac{n(\omega_{\mathbf{q}}) + 1 - f(\omega')}{\omega - \omega_\mathbf{q} - \omega' + i\eta} + \frac{n(\omega_{\mathbf{q}}) + f(\omega')}{\omega + \omega_\mathbf{q} - \omega' + i\eta} \right]. 
\end{multline}
In this equation, two terms contribute to $\mathrm{Im}\Sigma(\omega)$ for each $\bfk$,$\bfq$ pair. The first (and larger) contribution is from $\mathrm{Re}[g_{\mathbf{q}}(\omega)] \times \mathrm{Im}[ \int ...]$ which resembles the imaginary part of the FM self-energy with static $g$. It can be calculated from taking the poles of the fractions, to get
\begin{multline}
    \frac{1}{N_\mathbf{q}}\sum_{\mathbf{q}} \mathrm{Re}[g_{\mathbf{q}}(\omega)] (-\pi){} \\ [A'_{\mathbf{k}+\mathbf{q}}(\omega') (n(\omega_{\mathbf{q}}) + 1 - f(\omega')) \delta(\omega - \omega_\mathbf{q} - \omega') \\ + A'_{\mathbf{k}+\mathbf{q}}(\omega') (n(\omega_{\mathbf{q}}) + f(\omega')) \delta(\omega + \omega_\mathbf{q} - \omega')]
\end{multline}

The second part is $\mathrm{Im}[g_{\mathbf{q}}(\omega)] \times \mathrm{Re}[ \int ...]$. We avoid directly evaluating the $\frac{1}{\omega}$ contributions to $\mathrm{Re}\Sigma$, because the $g(\omega)$ from AC  may be inaccurate at large $\omega$. Instead, we evaluate the $i\nu_m$ sum on the Matsubara axis and perform AC (This continuation is less concerning because of the slower frequency dependence of $\mathrm{Re}\Sigma(\omega)$ as well as the overall smaller magnitude of the $\mathrm{Im}[g_{\mathbf{q}}(\omega)] \times \mathrm{Re}[ \int ...]$ term). 
Then, the second contribution to $\mathrm{Im}\Sigma(\omega)$ is
\begin{multline}
    -\frac{1}{N_\mathbf{q}}\sum_\mathbf{q}\mathrm{Im}[g_{\mathbf{q}}(\omega)] \times \\\mathrm{Re}\left[\sum_{i\nu_m}[G_{\mathbf{k}+\mathbf{q}}g_{ -\mathbf{q}}](i\omega_n + i\nu_m) D_{\mathbf{q}}(i\nu_m)\right](\omega)
\end{multline}

\begin{figure}[h]
    \centering
    \includegraphics[width=1.0\linewidth]{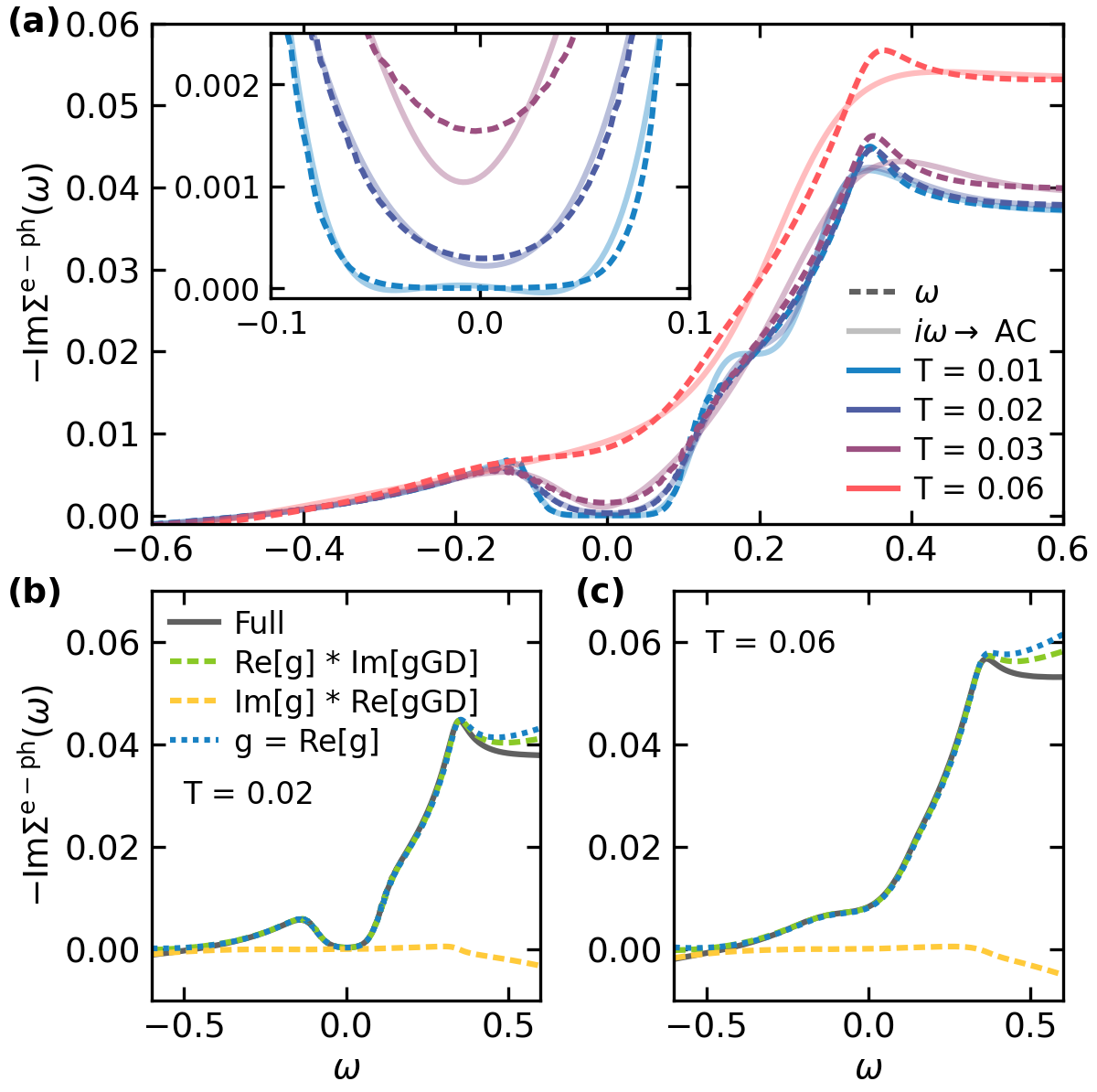}
    \caption{(a) Comparison of $\mathrm{Im}\Sigma(\omega)$ evaluated on the real frequency axis versus the AC of the Matsubara axis evaluation. (b) Contributions to the full $\mathrm{Im}\Sigma(\omega)$ described in the text and value using only $\mathrm{Re}[g(\omega)]$ at $T = 0.02$ and $T = 0.06$.}
    \label{fig:sigma-elph-method-comp}
\end{figure}

By combining the two terms, we can get an accurate calculation of $\mathrm{Im}\Sigma(\omega)$ for transport calculations.
\\
\indent
To illustrate these approaches, we plot $\mathrm{Im}\Sigma(\omega)$ evaluated on the real and imaginary axis in Fig.~\ref{fig:sigma-elph-method-comp}(a). The two approaches yield nearly identical results, but the real frequency evaluation resolves certain features better. This is especially important for obtaining a physical scattering rate at low $\omega$ and low $T$ (see inset). Although small, the unphysical features in the ACed self-energy can impact the calculated Seebeck coefficient significantly. We also plot the contribution to the real frequency calculation from each term discussed above, and the value if only the real part of $g(\omega)$ is used for a low temperature $T = 0.02$ (Fig.~\ref{fig:sigma-elph-method-comp}(b)) and a high temperature $T = 0.06$ (Fig.~\ref{fig:sigma-elph-method-comp}(c)). Although the standard contribution from $\mathrm{Re}[g(\omega)]$ dominates, there are some non-negligible contributions from $\mathrm{Im}[g(\omega)]$, particularly at high $|\omega|$. 

\begin{figure}[h]
    \centering
    \includegraphics[width=1.0\linewidth]{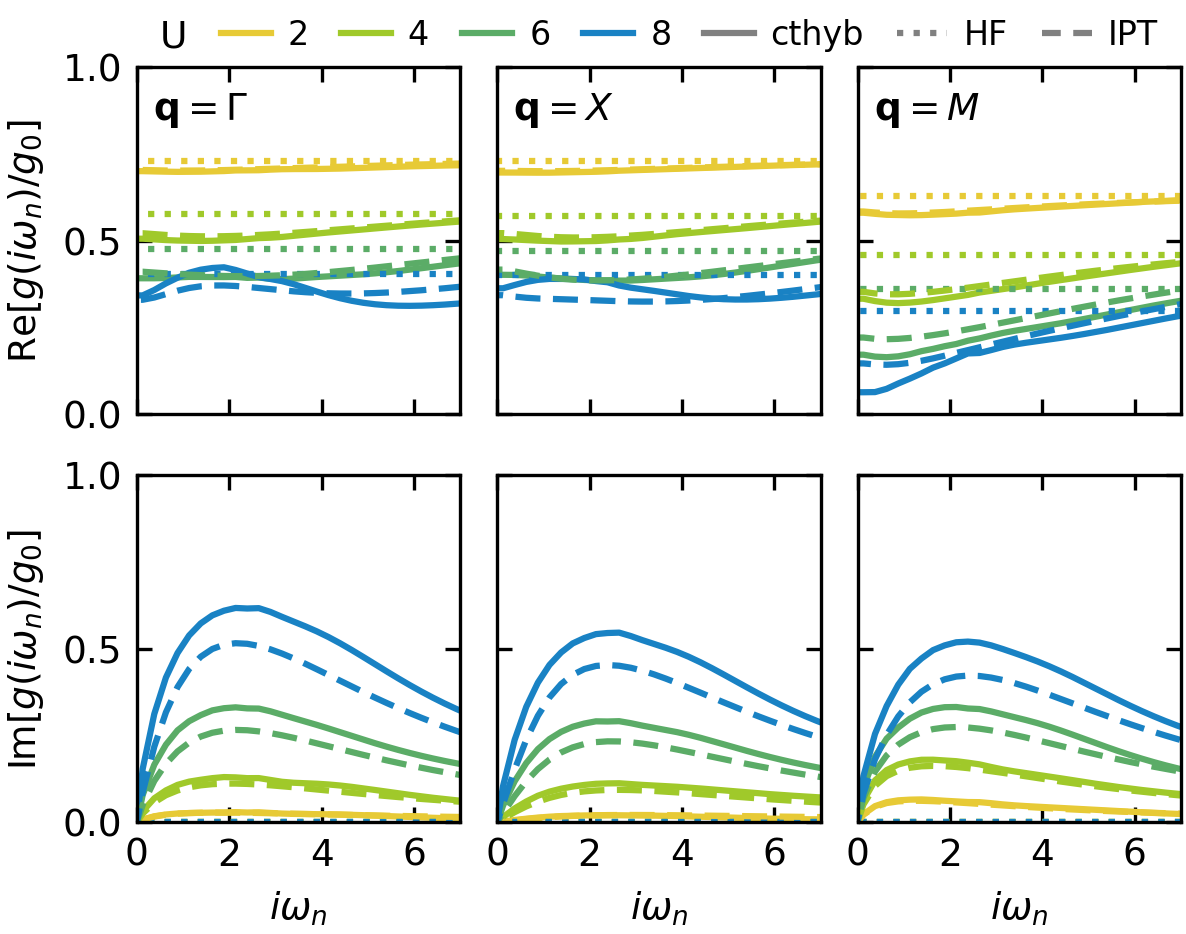}
    \caption{Comparison of DMFT e-ph coupling on the Matsubara axis at high symmetry points with IPT, static Hartree-Fock, and numerically exact CTHYB solvers. Top and bottom rows show real and imaginary components of $g(i\omega_n)$, respectively. All calculations are at $n = 0.8$ and $T = 0.04$.}
    \label{fig:g-solver-comp}
\end{figure}

\textit{Comparison of Different Solvers}\textemdash
We compare the e-ph coupling at high symmetry $\bfq$ points calculated with different impurity solvers in Fig.~\ref{fig:g-solver-comp}. The IPT solver used in this work agrees nearly exactly with the numerically exact continuous time Monte Carlo hybridization expansion solver~\cite{parcollet_triqs_2015, seth_triqscthyb_2016} at $U \leq 4$ and continues to be qualitatively accurate at $U$ up to 8. We note that a static Hartree solver accounts for much of the suppression of e-ph coupling by the Coulomb interaction, but by construction captures none of the frequency dependence.

\indent
\textit{Numerical Parameters}\textemdash
We perform all Matsubara axis calculations with 500 imaginary frequencies each positive and negative and, where applicable, 10000 points on the imaginary time grid. We calculate real frequency self-energy on a mesh from $-1$ to $1$ with spacing $0.002$, and linearly interpolate to a frequency mesh from $-10T$ to $10T$ with spacing $0.002T$ ($0.001T$) above (at and below) $T = 0.02$ for transport. 
\\
\indent 
We use a 256 $\times$ 256 $\bfk$ grid for DMFT calculations in the primitive cell and an equal density in supercells. We calculate self-energy on a 4 $\times$ 4 $\bfk$ grid summing over a 256 $\times$ 256 $\bfq$ grid for Matsubara axis calculations and a 512 $\times$ 512 (1024 $\times$ 1024) $\bfq$ grid above (at and below) $T = 0.02$ for real frequency calculations. We use Fourier interpolation to interpolate the e-ph contribution to self-energy to a 512 $\times$ 512 (1024 $\times$ 1024) $\bfk$ grid above (at and below) $T = 0.02$. 
\\
\indent
We use 40 DMFT self-consistency iterations in the primitive cell and 20 iterations in the finite difference cells to converge the calculations.
In all cases in which AC is used, we use Pad\'e AC with 20 coefficients. We use the {\sc TRIQS} code~\cite{parcollet_triqs_2015} for all DMFT and Green's function calculations.
\\
\indent 
\textit{Comparison to DMFT with e-ph in Impurity}\textemdash
A central concept in our work is that strong local correlation gives rise to a frequency dependence in the e-ph coupling and a corresponding particle-hole asymmetry in the scattering rate. Below, we show that the same conclusion is reached if the interplay between e-ph and e-e interactions is treated by including both terms within the quantum impurity model of DMFT. We solve this system following previous work~\cite{werner_efficient_2007, coulter_electronphononcoupling_2026} using the CTSEG quantum impurity solver~\cite{parcollet_triqs_2015, kavokine_ctseg_2025}, using the 2D square lattice and phonon frequency $\omega_0 = 0.1$ for consistency. We emphasize that this comparison is qualitative because the two approaches make different approximations: the CTSEG calculation includes all local e-e and e-ph diagrams, while the calculations in the main text includes non-local e-ph diagrams but in a perturbative form using a correlation-modified $g$ and $G$. Furthermore, the AC of the CTSEG is less accurate due to Monte Carlo noise. 
\\
\begin{figure}[h]
    \centering
    \includegraphics[width=\linewidth]{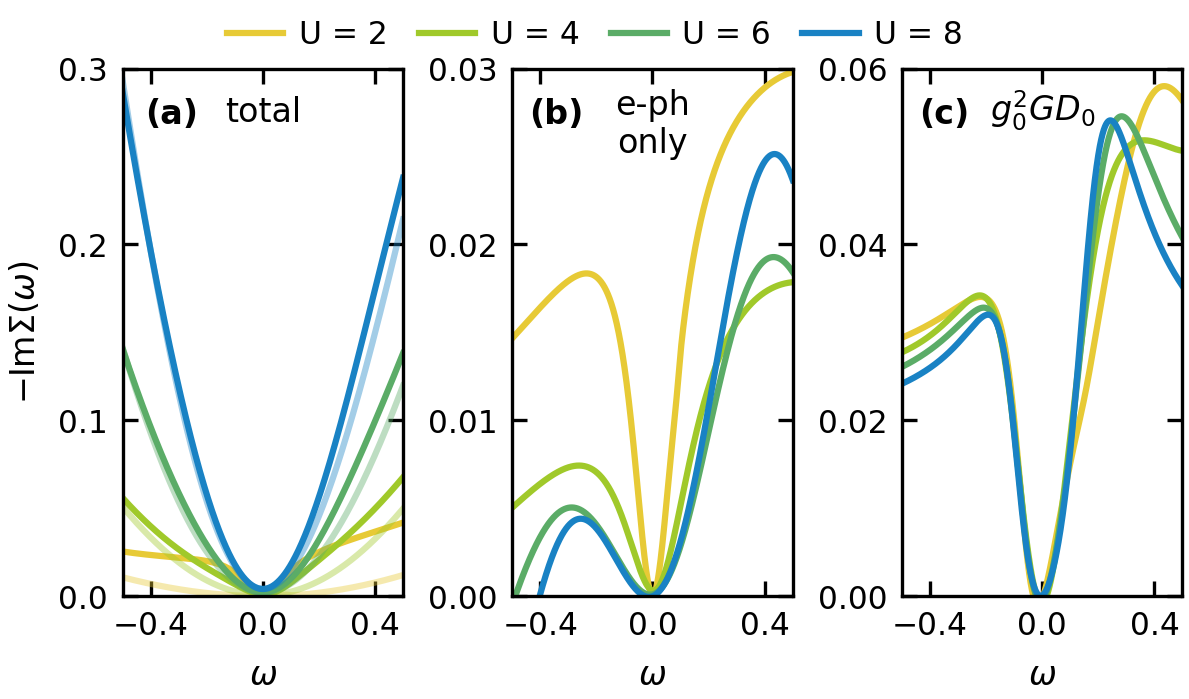}
    \caption{(a) Electron self-energy calculated in the Hubbard-Holstein model with (solid lines) an without (translucent lines) e-ph coupling. (b) e-ph contribution to the self-energy, calculated as the difference of the aforementioned self-energies, and (c) lowest order e-ph self-energy calculated with the non-interacting e-ph coupling. In all cases, $T = 0.02$, $n = 0.8$, $\omega_0 = 0.1$, and $g_0 = 0.25$.}
    \label{fig:ctseg}
\end{figure}
\indent 
We calculate the e-ph contribution to the imaginary part of the electron self-energy by subtracting the self-energy at $g_0 = 0$ from the self-energy with finite e-ph coupling (Fig.~\ref{fig:ctseg}(a)). We compare the result, shown in Fig.~\ref{fig:ctseg}(b), to the lowest order local self-energy with the bare e-ph coupling $g_0^2 T \sum_{i\nu_m} G(i\omega_n + i\nu_m)D_0(i\nu_m)$, shown in Fig.~\ref{fig:ctseg}(c). The e-ph contribution to self-energy predicted by CTSEG is lower in magnitude and exhibits a greater frequency dependence than the bare coupling approximation, in agreement with the results found in this work from computing correlation modified e-ph coupling within DMFT.

\end{document}